\documentclass[10pt,twocolumn]{article}
\usepackage[margin=0.75in]{geometry}
\usepackage{graphicx}
\usepackage{booktabs}
\usepackage{url}
\usepackage{xcolor}
\usepackage{listings}
\usepackage[compact]{titlesec}
\usepackage{times}
\title{\textbf{Verdicts, Not Traces: Cross-Layer Profiling of Language-Model
Training with an In-Process Rules Engine}}
\author{Nilesh Shinde\\
\small Aurora Innovation\\
\small\texttt{github.com/nshinde/torchguard}}
\date{}

\begin{document}
\maketitle

\begin{abstract}
Profiling large-model training forces a choice between heavyweight trace
capture, impractical to leave enabled, and node-level telemetry that
cannot see inside the training loop. We present \textbf{torchguard}, an
in-process PyTorch profiler that evaluates operator-authored YAML rules
against always-on per-step signals and emits \emph{verdicts}, diagnoses
with evidence, rather than traces, integrated into a cross-layer stack
with \textbf{stallscope}, a node-level GPU/RDMA telemetry agent, and
\textbf{nccl-doctor}, a post-hoc NCCL log analyzer. Training three structurally
different 125M-parameter language-model architectures (autoregressive
transformer, masked diffusion LM, and Mamba) under one shared rule file on
an 8-GPU node, the verdict stream alone cleanly separates all three with no
per-model tuning, at a wall-clock cost indistinguishable from an unprofiled run in a
125M A/B comparison; a 1.3B run checks the stack holds at realistic step times. Controlled fault injection validates the detectors on
injected faults, including rank-level localization of a throttled GPU. Moving the same model to commodity 2-node fabrics, over both RoCE and
TCP against a single-GPU control on identical hardware, then yields the
sharpest lesson: where communication costs 4.7--7.0$\times$ throughput,
host-side hooks barely move, while NIC byte counters and an
unaccounted-wall-time watchdog expose the degradation. All tools, the harness, and the data are
open source.
\end{abstract}

\section{Introduction}

Observability for distributed training is split across layers that do not
talk to each other. In-framework profilers (PyTorch
Profiler/Kineto~\cite{kineto}) produce rich traces but with overhead and
artifact volume that make them a debugging tool, not a monitoring one:
production experience at 10,000-GPU scale reports 5--30\% overhead and
trace volumes that make always-on deployment
impractical~\cite{argus}. Node- and fabric-level telemetry
(DCGM~\cite{dcgm}, RDMA hardware counters) is cheap enough to leave on but is blind to training-loop semantics, and
cannot distinguish a dataloader stall from a communication stall from a
slow backward pass. Meanwhile,
studies of large production runs report that stragglers and fail-slow
behavior are more often caused by software-level effects, such as garbage
collection and workload imbalance, than by broken hardware~\cite{bytedance},
which is precisely the regime where neither layer alone is diagnostic.

Our position is that the missing piece is small and buildable: an
\emph{always-on, in-process} layer that (i) samples per-step timing
decomposition with strictly bounded cost, (ii) evaluates operator-authored
rules over those signals, (iii) compares itself against its peer ranks, and
(iv) emits verdicts with evidence, escalating to deep capture or to
fabric-level correlation only when a rule fires. This paper describes that
layer, torchguard, and evaluates the resulting three-layer stack on a
question a tool vendor cannot answer with synthetic data: \emph{do real
architectures produce separable signatures under these rules on real
hardware?}

We choose three architectures whose execution profiles should differ by
construction. GPT-AR is a GPT-2-small-class causal transformer, the
best-understood baseline. MDLM~\cite{mdlm} is a masked diffusion language
model: each step draws a masking rate $t \sim U(0,1)$, so per-step compute
and gradient content vary stochastically. Mamba~\cite{mamba} is a selective
state-space model whose recurrent selective-scan backward is
architecturally unlike attention. If the stack is useful, these should be
distinguishable from verdicts alone, and rules should stay quiet where the
platform genuinely removes a bottleneck.

\textbf{Contributions.} (1)~The torchguard design: zero-code-change
attachment, a YAML rule DSL with tiered actions (verdict, deep-dive
capture, cross-layer correlate), and cross-rank peer-deviation detection
over a side channel. (2)~A measured, three-architecture evaluation on an
8$\times$A100-SXM4 node showing clearly separable verdict signatures.
(3)~Two deployment lessons that apply to any hook-based profiler:
module-level backward hooks mismeasure embedding-input models, and
host-side timing observes CUDA enqueue rather than execution.

\section{The Stack}
\label{sec:stack}

\textbf{torchguard (in-process).} Attachment is one line:
\texttt{guard, loader = torchguard.watch(model, optimizer, dataloader,
rules=...)}. Forward/backward pre/post hooks, an optimizer-step wrapper,
a dataloader wrapper, and \texttt{gc} callbacks decompose each step into
dataloader, forward, backward, optimizer, communication, and GC-pause
time, plus peak memory. Rules are data, not code:

\noindent\begin{minipage}{\columnwidth}
\begin{lstlisting}
- id: backward_dominated
  when: "backward_ms > 2.5 * forward_ms
         and step_time_ms > 50"
  for_steps: 5
  severity: warning
  actions: [emit_verdict]
\end{lstlisting}
\end{minipage}

\begin{figure}[b]
\centering
\includegraphics[width=0.90\columnwidth]{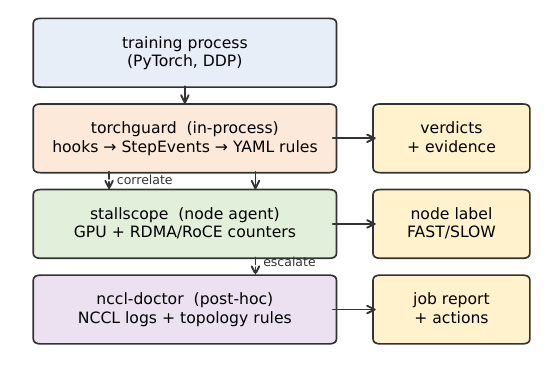}
\caption{The three-layer stack. torchguard runs inside the training
process and emits verdicts; rules can escalate to bounded trace capture or
correlate with the stallscope node agent over a Unix socket; nccl-doctor
analyzes each job's NCCL logs and topology post hoc.}
\label{fig:stack}
\end{figure}

Actions escalate: \texttt{emit\_verdict} attaches the triggering signals as
evidence; \texttt{escalate\_deep\_dive} enables a bounded
\texttt{torch.profiler} window only after a rule fires;
\texttt{correlate} queries the stallscope node agent over a Unix socket so
fabric-level findings attach to in-process alerts. Cross-rank detection
all-gathers a chosen metric every $N$ steps and flags ranks whose modified
z-score against the cohort median exceeds a threshold; ranks doing
identical data-parallel work should look identical, so deviation from the
cohort catches fail-slow ranks that individually pass health checks.

DDP gradient communication is attributed via a timed communication hook
that wraps the bucket all-reduce future and reports wall time from hook
entry to future completion. Two limits matter up front. Buckets overlap in flight, so this measures
communication \emph{activity}, an upper bound on exposed communication
time; and the future completes at \emph{enqueue} granularity, so it
reports when the host handed work to the device, not when the exchange
finished. On a fast fabric the two nearly coincide; on a slow one they
diverge without bound (\S\ref{sec:fabric}). Communication attribution
here is a host-side enqueue signal throughout, never wire time.

\textbf{stallscope (node agent).} A stdlib-only sampler reads
\texttt{nvidia-smi}, \texttt{/proc}, RDMA/RoCEv2 sysfs counters, PFC pause
counters, and scheduler context on an interval, applies delta-based rules,
and labels the node \texttt{FAST}/\texttt{SLOW}/\texttt{FAIL\_RISK} with a
bottleneck hint.

\textbf{nccl-doctor (post-hoc).} A wrapper around the training launch
captures NCCL debug logs, topology XML, hardware counters, and host state,
then applies 17 rules covering fabric, topology, and NCCL configuration to
produce a verdict with prioritized remediation actions.

\section{Experimental Setup}

We train three models from scratch on a single Lambda Cloud
8$\times$A100-SXM4-80GB (NVSwitch) node, PyTorch 2.7.0, NCCL over 24
channels, 600 steps each of 8-way DDP on a 226M-token OpenWebText sample,
per-GPU batch 16 at 1{,}024-token context (131K tokens/step). GPT-AR is a
12-layer, 768-dim causal transformer (124.4M params). MDLM matches that
backbone bidirectionally with continuous-time conditioning and
$1/t$-weighted masked-denoising loss (129.1M). Mamba is 24 layers at
768-dim using the official fused selective-scan kernels (129.2M). All models share the tokenizer, data pipeline, optimizer, and
torchguard rule file; architecture is the intended experimental
variable. stallscope samples every
5\,s; nccl-doctor wraps every launch. Training losses fall smoothly for
all three (5.62, 7.33 ELBO-weighted, and 4.68 at step 600), confirming the
runs are healthy learning processes rather than benchmarks of broken code.
Hardware: the three-architecture runs above and the cost baseline of
\S\ref{sec:cost} used 8$\times$A100-SXM4-80GB nodes at a 400\,W cap; the
fabric runs (both instance pairs) and the single-GPU control of
\S\ref{sec:fabric} used one A10 (24\,GB, 150\,W) per node; all of these
are nvidia-smi-confirmed. The 1.3B session is the exception. It recorded no nvidia-smi output, and
the harness's memory-sized batch selection took the $\le$60\,GB branch,
which indicates a 40\,GB node. We report it as unconfirmed rather than assume it matches the 80\,GB
sessions. The harness, rule files, and recorded artifacts are at
\texttt{github.com/nshinde/gpu-arch-profiling}; the three tools are at
\texttt{github.com/nshinde/} \texttt{torchguard},
\texttt{stallscope} and \texttt{nccl-doctor}.

\section{Results}

\begin{table}[t]
\centering
\caption{Measured per-model profile (median over steps 20--599, rank 0).
Times are host-observed (see \S\ref{sec:lessons}); comm activity is a
host-side enqueue signal (\S\ref{sec:stack}).}
\label{tab:main}
\small
\begin{tabular}{lrrr}
\toprule
 & GPT-AR & MDLM & Mamba \\
\midrule
params (M) & 124.4 & 129.1 & 129.2 \\
tokens/s (8 GPU) & 1.10M & 1.05M & 0.60M \\
wall step (ms) & 119.0 & 124.8 & 219.0 \\
host-observed (ms) & 25.3 & 27.8 & 125.8 \\
\quad forward (ms) & 7.5 & 8.4 & 24.8 \\
\quad backward (ms) & 12.4 & 14.0 & 65.1 \\
\quad comm activity (ms) & 1.6 & 1.7 & 1.6 \\
bwd/fwd ratio & 1.64 & 1.66 & \textbf{2.63} \\
comm burstiness (cv) & 0.13 & \textbf{0.19} & 0.09 \\
steps w/ GC pause & 30 & 30 & \textbf{427} \\
peak mem (GB) & 16.5 & 16.5 & 16.7 \\
\midrule
Verdicts: backward-dom. & 0 & 0 & \textbf{61} \\
Verdicts: peer deviation & 4 & \textbf{19} & 7 \\
Verdicts: comm-bound & 0 & 0 & 0 \\
\bottomrule
\end{tabular}
\end{table}

\begin{figure}[t]
\centering
\includegraphics[width=0.95\columnwidth]{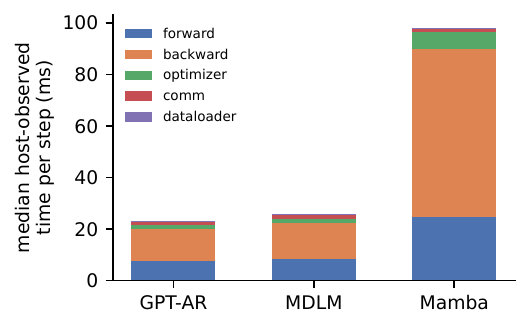}
\caption{Host-observed step decomposition. The transformers are
near-identical; Mamba's backward dominates.}
\label{fig:breakdown}
\end{figure}

\begin{figure}[t]
\centering
\includegraphics[width=0.95\columnwidth]{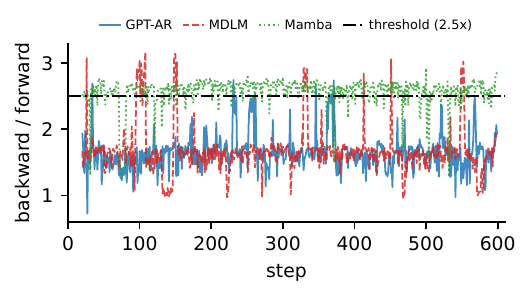}
\caption{Backward/forward ratio per step. Mamba stays above the 2.5
threshold; the transformers cross it only transiently, which the rule's
five-step sustain requirement filters (\S\ref{sec:robust}).}
\label{fig:ratio}
\end{figure}

\textbf{The verdict stream identifies Mamba as compute-bound and
backward-dominated.} Mamba's median backward/forward ratio is 2.63 against
1.64--1.66 for both transformers (Table~\ref{tab:main},
Fig.~\ref{fig:ratio}), tripping \texttt{backward\_dominated} on 61 steps
while every communication-related rule stays silent (communication is
1.3\% of its host-observed step). A network-only observability stack sees
a healthy fabric here and has nothing to report; the in-process layer is
what carries the diagnosis. Mamba also shows an order-of-magnitude more
GC activity (427 of 580 steps vs.\ 30), consistent with Python-side churn
in the Triton kernel dispatch path, which is exactly the kind of
software-level cause production straggler studies highlight~\cite{bytedance}.

\textbf{MDLM's stochastic masking is visible as cross-rank imbalance and
communication burstiness.} Each MDLM rank draws its own masking rates, so per-rank step times
genuinely diverge. Peer-deviation verdicts fire 19 times against 4 for
GPT-AR under identical detection settings (Table~\ref{tab:main}), and
MDLM shows the highest communication burstiness (cv 0.19, max bucket-activity 5.7\,ms vs.\ 4.2\,ms for GPT-AR).
At this scale on NVSwitch the effect is variance, not a stall; the value of the measurement is that the \emph{same} detector that
flags fail-slow ranks also quantifies an architecture-intrinsic
imbalance.

\textbf{Correct negatives matter.} \texttt{comm\_stall} (communication
$>$30\% of step) never fired: on an NVSwitch-connected single node,
125M-parameter gradient exchange is 1.6--1.7\,ms of activity per step.
The rule staying silent where the platform removes the pathology is the
intended behavior of verdict-first design, and it localizes where this
regime would change: multi-node RoCE/IB fabrics, where fabric-level counters and the
\texttt{correlate} action would carry the diagnosis. \S\ref{sec:fabric}
measures that regime, and reports which counters a commodity NIC actually
exposes.

\textbf{The other layers agree.} stallscope labeled all three runs
compute-active (mean GPU utilization 99\%+, with clock-throttle reasons
surfaced on all 8 GPUs) and never raised fabric congestion or error
reasons. nccl-doctor parsed all 8 ranks' NCCL logs per run, confirmed 24
NVLink channels with no degraded links, and returned \texttt{HEALTHY} for
all three jobs, i.e., no false positives on a genuinely healthy node.

\section{Controlled Fault Injection}
\label{sec:inject}

Observational separation (\S4) shows the rules distinguish
architectures; controlled injection tests detection and rank
localization. We injected four faults into
GPT-AR runs on the same node and checked whether the verdict stream names
the fault and, where applicable, the culprit rank.

\begin{table}[t]
\centering
\caption{Injection outcomes. ``Localized'' means the verdict's evidence
identifies the injected rank.}
\label{tab:inject}
\scriptsize
\begin{tabular}{p{2.35cm}p{2.6cm}p{2.6cm}}
\toprule
Injected fault & Expected & Observed \\
\midrule
GPU 3 clocks locked (210\,MHz, 200 steps) & peer deviation, rank 3 &
21 peer verdicts on comm activity; \textbf{17/21 name rank 3} (4 early-step
warmup misses) \\
\addlinespace
Clock lock released after $\sim$60\,s (300 steps) & alerts cease
post-restore & verdicts span steps 0--250; \textbf{none in the final 50
steps} after restoration \\
\addlinespace
300\,ms sleep per batch in \texttt{\_\_getitem\_\_} (100 steps) &
dataloader stall on all ranks & \textbf{50/50} eligible windows flagged on
every rank; step-regression critical fires as correct collateral \\
\addlinespace
40\,ms sleep in one rank's forward & peer deviation on forward time &
\textbf{missed at first}: the injection hook registered before torchguard's,
placing the delay outside the measured window; after reordering, the
deviation is caught with the injected delay visible in the evidence
(z up to 49) \\
\bottomrule
\end{tabular}
\end{table}

The clock-lock case is the sharpest result. The slowed rank presents to
every \emph{other} rank as elevated communication wait, the classic
straggler-masquerading-as-network-problem confusion. Cohort comparison
resolves it to the culprit, and stallscope independently reports the
throttle reason on the same GPU. The injection campaign also exposed a detector weakness we did not
anticipate. When a fault slows \emph{all} ranks uniformly (the dataloader
case), cohort variance collapses and the median absolute deviation
shrinks, so modified z-scores of 5--10 fire on ranks only 0.2--0.3\%
above the median. Peer deviation therefore needs a relative
magnitude floor in addition to a z threshold.

\section{Cost Against Alternatives, and at Scale}
\label{sec:cost}

\begin{table}[b]
\centering
\caption{Same workload (GPT-AR 124M, 120 steps, 8$\times$A100-80GB),
three profiling configurations, end to end; mean $\pm$ s.d.\ over five
repetitions.}
\label{tab:baseline}
\small
\small
\setlength{\tabcolsep}{3.5pt}
\begin{tabular}{@{}lrrr@{}}
\toprule
 & none & torchguard & torch.prof. \\
\midrule
wall time (s) & $14.88$ & $\mathbf{15.03}$ & $17.61$ \\
~~s.d. & $0.23$ & $0.27$ & $0.33$ \\
vs.\ none & --- & $+1.0\%$ & $+18.3\%$ \\
~~95\% CI & --- & $[-1.2,3.1]$ & $[15.9,20.7]$ \\
artifacts (B/step) & 17 & 319 & $\sim$0.7M$^{\dag}$ \\
deployment & --- & always-on & windowed \\
\bottomrule
\end{tabular}
\par\smallskip
\scriptsize Five repetitions per configuration, varying seed. The torchguard
overhead is not distinguishable from zero ($|t|=0.89$); we read the
interval as an upper bound near 3\%, not a measured cost.
$^{\dag}$Chrome-trace volume per profiled step measured in a controlled
single-GPU environment; trace export in the 8-rank run failed silently due
to concurrent per-rank writes to shared filenames, itself a small
illustration of why trace-based capture is operationally fragile.
\end{table}

End to end, always-on torchguard is indistinguishable from an unprofiled
run at this scale. Over five repetitions its overhead is $+1.0\%$ with a
95\% confidence interval of $[-1.2, +3.1]\%$, so it is not
distinguishable from zero and is bounded above near 3\%
(Table~\ref{tab:baseline}). Windowed
torch.profiler costs $+18.3\%$ $[+15.9, +20.7]\%$ and three orders of
magnitude more bytes per observed step. A single 1.3B-scale validation run (24$\times$2048, batch 4/GPU,
351\,ms wall steps, 93K tokens/s) trains healthily with the verdict stream
quiet apart from 7 peer-deviation alerts of the variance-floor kind
discussed above; it checks that the stack holds at a realistic step time,
not that overhead scales in general.

The 1.3B run also resolved an apparent contradiction in our own
telemetry. torchguard's self-reported overhead reads 42\% at 125M and
52\% at 1.3B against host-observed step time, while A/B wall time shows
$\sim$0\% real cost. The metric times the step-finish hook, which
includes the peer check's all-gather on the default NCCL group; that
collective enqueues behind all in-flight training kernels, so the hook
\emph{waits} for GPU work that would have run anyway and books the wait as
overhead. The conflation grows with model compute (104\,ms/step at 1.3B
vs.\ 10--15\,ms at 125M, matching the queue-drain prediction). Both fixes
are mechanical: move the peer collective to a CPU-side gloo group, and
time hooks with CUDA events.

\section{The Fabric Regime, Measured}
\label{sec:fabric}

\begin{table}[t]
\centering
\caption{What each signal concluded. All three columns are the same
two A10 instances in one session, identical model, data, batch and step
count; only the fabric differs. Each transport lights up exactly one
counter family, and only those counters and the watchdog identify the
comm-bound runs as degraded.}
\label{tab:layers}
\footnotesize
\begin{tabular}{@{}p{1.05in}rrr@{}}
\toprule
& 1-GPU ctrl & 2-node TCP & 2-node RoCE \\
\midrule
wall step & 194\,ms & 909\,ms & 1{,}357\,ms \\
tokens/s/GPU & 42.2K & 9.0K & 6.0K \\
fabric cost vs.\ ctrl & --- & 4.7$\times$ & 7.0$\times$ \\
\midrule
host: step time & 28.4\,ms & 32.4\,ms & 33.9\,ms \\
host: comm activity & 1.5\,ms & 2.1\,ms & 2.1\,ms \\
node: GPU util & 99\% & 100\% & 100\% \\
node: power (\% TDP) & 96\% & 56\% & 55\% \\
node: label & \texttt{FAST} & \texttt{FAST} & \texttt{FAST} \\
fabric: netdev bytes & 0.0\,GB & 100.8\,GB & 0.0\,GB \\
fabric: RDMA bytes & 0.0\,GB & 0.0\,GB & 104.8\,GB \\
achieved bandwidth & --- & 554\,MB/s & 386\,MB/s \\
watchdog: unacct. & 85\% & 96\% & 98\% \\
verdicts & 0 & 0 & 0 \\
\bottomrule
\end{tabular}
\end{table}

To exercise the communication-bound regime the NVSwitch node makes
impossible, we ran GPT-AR as 2-node, 1-GPU-per-node data parallelism on
commodity cloud instances, at per-GPU batch 8 and 1{,}024-token context
(8{,}192 tokens/GPU/step, sized to the A10) on TinyShakespeare for 200
steps. To separate the fabric from the hardware we
also ran a \emph{single-GPU control} on the same instance: identical
model, data, batch and step count, but \texttt{world\_size}~1, so the only
difference is the inter-node exchange. Over the same pair we then ran both
transports, the provider's RoCE path (ConnectX NICs, no GPUDirect) and
plain TCP sockets.

Forcing TCP is harder than it looks. \texttt{NCCL\_NET=Socket} alone is
silently ignored when the provider ships an external RDMA net plugin;
\texttt{NCCL\_NET\_PLUGIN=none} is needed to unload it, with
\texttt{NCCL\_IB\_DISABLE=1}. We do not take the environment on trust. stallscope records both counter
families, and each run lights up exactly one (Table~\ref{tab:layers}).
That is dispositive, since socket traffic traverses the kernel stack while
RoCE bypasses it. An earlier session
whose intended TCP run fell back to RDMA was caught this way.

The result is a negative one, and it exposes a fundamental limitation of
host-side attribution. Against the control, the fabric costs
4.7$\times$ throughput over TCP and 7.0$\times$ over RoCE; wall step goes
from 194\,ms to 909 and 1{,}357\,ms, so 79--86\% of every step is
attributable to the exchange. Yet the in-process view barely moves
(Table~\ref{tab:layers}): host-observed step time rises only from
28 to 34\,ms, comm activity from 1.5 to 2.1\,ms, and all three runs emit
zero communication verdicts.
As \S\ref{sec:stack} anticipated, the hook completes at enqueue
granularity, so the entire exchange hides in the inter-step gap no hook
spans: \texttt{comm\_stall} fails in the regime it was written for.

Table~\ref{tab:layers} shows why the \emph{signal} matters more than the
layer. NIC byte counters see the exchange the host misses: 100.8\,GB on
netdev under TCP and 104.8\,GB on the RDMA counters under RoCE, against a
theoretical ring-all-reduce volume of 99.5\,GB for 124M fp32 gradients
over 200 steps. Those counters also record an inversion we did not expect. The RDMA path
is \emph{slower} than sockets here, 386 against 554\,MB/s achieved. The
NCCL logs suggest why, reporting \texttt{GDR 0}, so RoCE stages through
host memory anyway and forfeits its advantage while adding verbs
overhead. Two earlier RoCE runs on a different instance pair reached 386 and
421\,MB/s, so the ceiling looks systematic rather than incidental. The congestion counters \S4 anticipated were not available at all. The
provider's NIC exposes no CNP or ECN sysfs entries and every PFC snapshot
is empty, so the byte counters alone carry the fabric-side diagnosis. Which fabric signals exist is itself
provider-dependent, a constraint any counter-based rule set must plan
for. But the same node layer's utilization heuristic is
actively misleading. \texttt{nvidia-smi} reports 100\% utilization
throughout both slow runs, because NCCL's communication kernels stay
resident while they wait on the wire, so stallscope's node label reads \texttt{FAST}/compute-bound on 179 of
230 samples across all four 2-node runs: a utilization-threshold monitor
would call a 4.7--7.0$\times$-degraded job healthy most of the time. Power draw, by contrast, separates them cleanly. The fabric-bound runs
draw 55--56\% of TDP against 96\% for the healthy control on the same
A10, and 98\% on the compute-saturated A100 node. Utilization and power disagree because they measure different
things, kernel residency versus work actually done, and only the second
notices that a resident kernel is waiting on the wire.
Finally, the host layer can at least \emph{detect} what it cannot
attribute: an
unaccounted-time watchdog (wall step from successive event timestamps
minus the sum of attributed components) separates the regimes at 85\% for the control against 96--98\% on the
fabric runs, and unlike the comm hook it requires no assumptions about
where the missing time went. We validated the rule offline by replaying it over the recorded per-step
timestamps of all ten runs in this paper: three architectures on NVSwitch
(600 steps each), the 120-step 125M cost baseline of \S\ref{sec:cost}, the
200-step 1.3B run, the single-GPU control, and four 2-node runs (200 steps
each), 3{,}010 steps total. The replay pairs successive step timestamps
from step 10 onward, so an $N$-step run contributes $N{-}11$ points; the Table~\ref{tab:main} medians instead use steps 20--599, a different
window for a different analysis. Of these, 2{,}443 points come from runs
whose raw artifacts we publish; the remainder are from sessions we did not
retain, including the 1.3B run. On this recorded evaluation set a 90\% threshold separates all 756
slow-fabric steps from all 2{,}254 healthy steps. We report the separation and its margin rather than precision and recall,
because the threshold was chosen by inspecting these same traces. This is
an evaluation-set result, not a validated production detector. The margin is 6.3 points (healthy maximum 89.0\%, on the single-GPU
control, whose short steps let the host race furthest ahead; slow-fabric
minimum 95.3\%, on the TCP run). Adding the control and the TCP run cut
that margin from 17 points to 6.3, which is the caveat above doing its
work: ten runs constrain the threshold noticeably less than seven did. Because the healthy baseline varies with architecture \emph{and}
hardware (38--42\% for Mamba and the 1.3B model, whose long kernels
overlap enqueue; 85\% for the A10 control, where a slower device and a
small model let the host run further ahead), the shipped version learns
its per-job baseline over the first steps rather than using a fixed
threshold. Both it and the peer-deviation magnitude floor are specified by the
sweeps of \S\ref{sec:robust} but not yet released in torchguard; the
replay implementation used here ships with the experiment harness.

\section{Rule Robustness}
\label{sec:robust}

Rules carry hand-chosen thresholds, so we asked how much of our
classification survives moving them. We replayed each rule over the recorded per-step signals of all ten runs
(3{,}010 steps), sweeping its threshold and recording the resulting
classification (Table~\ref{tab:robust}).

\begin{table}[t]
\centering
\caption{Threshold sensitivity, replayed offline over all ten runs
(3{,}010 steps). ``Invariant window'' is the threshold range over which the
reported classification is unchanged.}
\label{tab:robust}
\footnotesize
\begin{tabular}{@{}p{0.62in}p{0.42in}p{1.75in}@{}}
\toprule
Rule & Shipped & Invariant window \\
\midrule
backward-\newline dominated & 2.5$\times$ &
1.5--2.5$\times$: Mamba fires, transformers silent. Fails above
2.8$\times$ \\
\addlinespace
peer\newline deviation & $|z|>3$ &
any magnitude floor 1--5\% of cohort median: 21/21 true positives kept,
8/8 false positives removed \\
\addlinespace
unaccounted-\newline time watchdog & 90\% &
90--95\%: 756/756 slow-fabric steps caught, 0/2{,}254 healthy steps
flagged \\
\bottomrule
\end{tabular}
\end{table}

The watchdog is still the most forgiving, though less so than we first
measured. Healthy steps never exceed 89.0\% unaccounted and slow-fabric
steps never fall below 95.3\%, leaving a 6.3-point window in which
detection is perfect. At 85\% the false-positive rate is already 4.9\%,
and above 95\% true positives begin to drop. The peer-deviation floor
result is sharper still and converts the weakness of
\S\ref{sec:inject} into a design point: relative deviations of the
spurious alerts (uniform-slowdown runs) top out at 0.3\%, while the
clock-locked rank's smallest true alert is 9.7\%, a 30$\times$ gap, so any
floor in 1--5\% cleanly separates them. The sweeps fix both design points, though neither has shipped in
torchguard yet.

The backward-dominated rule is the fragile one, and the sweep is what
revealed it. Classification holds from 1.5$\times$ to 2.5$\times$, but at
2.8$\times$ Mamba stops firing entirely: its per-step ratio distribution
(p5 2.31, p95 2.73) overlaps MDLM's upper tail (p95 2.67). The medians are
well separated (2.63 vs.\ 1.64) but the tails are not, so what actually
buys the clean separation reported in \S4 is the rule's
\texttt{for\_steps: 5} sustain requirement suppressing transformer
excursions, not the threshold value. A rule's sustain requirement should therefore be reported alongside its
threshold.

We have not yet tested rules under dynamically varying sequence lengths or
variable-length batching, where per-step compute changes by design; the
sustain requirement that rescues the ratio rule here would likely need to
become an adaptive baseline. We flag this as the main open question for
rule robustness.

\section{Measurement Lessons}
\label{sec:lessons}

\textbf{Module-level backward hooks mismeasure LMs.} For models whose
inputs are token indices, no input requires gradients, so PyTorch fires
the module's full-backward hook as soon as output gradients exist, at the
\emph{start} of backward; naive hook-to-hook timing reports
$\approx$0\,ms. We fixed this in torchguard with per-parameter
post-accumulate-grad hooks: the last parameter gradient written marks the
true end of backward. We found the fix through this deployment; it survives the tool's full test suite, and applies to any hook-based profiler.

\textbf{Host-side timing observes enqueue, not execution.} With
asynchronous CUDA execution, hook timestamps measure kernel-launch
activity on the host. Our harness synchronizes each step on the loss
value, so wall step time (119--219\,ms) exceeds host-observed step time
(25--126\,ms); the gap is GPU execution the host does not wait on
inside the measured window (Table~\ref{tab:main}). Host-observed
decomposition remains diagnostic, as the ratios and verdict separations
above show, and enqueue-side stalls are precisely how dataloader, GC, and
Python-dispatch pathologies present. But absolute attribution of GPU time
requires CUDA events, which we plan as an opt-in timing backend; papers
and tools reporting hook-based ``forward/backward time'' should state
which side of the async boundary they measure.

\textbf{Self-reported overhead requires an async-aware definition.}
As \S\ref{sec:cost} shows, a hook-span overhead metric on an asynchronous
device mislabels queue-drain waits as cost. The trustworthy number is the
A/B wall-clock delta, which is $\approx$0 here; the self-reported fraction
remains useful only once synchronization wait is measured separately.

\section{Related Work}

Kineto/PyTorch Profiler~\cite{kineto} provides trace capture we treat as
an escalation target, not an always-on layer. DCGM~\cite{dcgm} and fabric
counters inform stallscope's node view. Lin et al.'s what-if straggler
study~\cite{bytedance} motivates peer-relative detection and
software-cause priors. MDLM~\cite{mdlm} and Mamba~\cite{mamba} define the
architectures whose training-time signatures we measure.

The closest system is ARGUS~\cite{argus}, an always-on production tracer
for 10,000-GPU clusters that also decomposes observation across host and
device layers, holds total overhead under 2\%, and performs cross-rank
attribution. It reaches always-on viability by \emph{compressing} traces
(roughly 3{,}700$\times$) and analyzing them centrally; we instead avoid
producing traces at all, evaluating operator-authored rules in-process and
emitting verdicts, which trades ARGUS's post-hoc analytical generality for
a rule set an operator can read, version, and extend. The two approaches
agree on a point our injection campaign reproduced independently: compute
stragglers routinely masquerade as communication symptoms
(\S\ref{sec:inject}), so cross-rank comparison, not per-rank thresholds,
is what localizes them. ARGUS's scale is the evidence our single-node
study lacks; our rule sweeps (\S\ref{sec:robust}) are the threshold
analysis its trace-based design does not need.

\section{Limitations and Future Work}

Our evidence covers two axes unevenly. We scale to 1.3B parameters on a
single node (\S\ref{sec:cost}), but every multi-node measurement is 2
nodes at 125M, so the fabric findings rest on the smaller model. The fabric comparison is 2 nodes with one GPU each, so it exercises a
single inter-node link rather than a congested many-rank fabric. We also
evaluate DDP only; strategies that reshape the backward pass (FSDP,
pipeline, activation checkpointing) change what these hooks can observe,
and measuring that is the next step. Also planned: larger multi-node runs
with injected congestion on a fabric that exposes CNP/ECN and PFC
counters (the commodity NIC of \S\ref{sec:fabric} did not), where those
deltas should carry the verdicts, and a
CUDA-event timing backend.

\section{Conclusion}

Three architectures, one rule file, no per-model tuning: the verdict
stream alone separates a compute-bound recurrent-scan model, a
stochastically imbalanced diffusion LM, and a well-behaved autoregressive
baseline, at no measurable cost in the 125M A/B, and the stack holds
unchanged at 1.3B.
Where it fails, on a comm-bound fabric, it fails for a reason we can
state and detect. Verdict-first, cross-layer profiling is practical for
always-on deployment and already diagnostic.

\end{document}